\pdfoutput=1
\documentclass[10pt,conference]{IEEEtran}

\newif\ifanonymous
\anonymousfalse
\newif\ifarxiv
\arxivtrue

\usepackage[utf8]{inputenc}
\usepackage[T1]{fontenc}
\usepackage{amsmath}
\usepackage{graphicx}
\usepackage{array}
\usepackage[table]{xcolor}
\usepackage{colortbl}
\usepackage{enumitem}
\usepackage{needspace}
\usepackage{cite}
\usepackage{url}

\newcommand{\para}[1]{\vspace{0.1em}\par\noindent\textbf{#1.}\ \ignorespaces} 
\newcommand{\anon}[2][ANONYMIZED]{\ifanonymous#1\else#2\fi}

\providecommand{\Description}[1]{}

\makeatletter
\long\def\@makecaption#1#2{%
  \ifx\@captype\@IEEEtablestring
    \footnotesize\bgroup\par
      {\centering\@IEEEtabletopskipstrut{\normalfont\footnotesize\bfseries #1}\par}%
      \setbox\@tempboxa\hbox{\normalfont\footnotesize #2}%
      \ifdim \wd\@tempboxa >\hsize
        \noindent\parbox[t]{\hsize}{\normalfont\footnotesize #2}\par
      \else
        \hbox to\hsize{\normalfont\footnotesize\hfil\box\@tempboxa\hfil}\par
      \fi
      \addvspace{0.5\baselineskip}%
    \egroup
    \@IEEEtablecaptionsepspace
  \else
    \@IEEEfigurecaptionsepspace
    \setbox\@tempboxa\hbox{\normalfont\footnotesize {\bfseries #1.}\nobreakspace\nobreakspace #2}%
    \ifdim \wd\@tempboxa >\hsize
      \setbox\@tempboxa\hbox{\normalfont\footnotesize {\bfseries #1.}\nobreakspace\nobreakspace}%
      \parbox[t]{\hsize}{\normalfont\footnotesize\noindent\unhbox\@tempboxa#2}%
    \else
      \hbox to\hsize{\normalfont\footnotesize\hfil\box\@tempboxa\hfil}%
    \fi
  \fi}
\makeatother

\begin{document}

\title{Teaching Concurrent Algorithms with Lincheck and IntelliJ IDEA}

\ifanonymous
  \author{\IEEEauthorblockN{Anonymous Author(s)}}
\else
  \author{%
    \IEEEauthorblockN{Nikita Koval}
    \IEEEauthorblockA{JetBrains, Netherlands\\nikita.koval@jetbrains.com}
    \and
    \IEEEauthorblockN{Burcu Kulahcioglu Ozkan}
    \IEEEauthorblockA{Delft University of Technology, Netherlands\\b.ozkan@tudelft.nl}
    \and
    \IEEEauthorblockN{Arie van Deursen}
    \IEEEauthorblockA{Delft University of Technology, Netherlands\\arie.vandeursen@tudelft.nl}}
\fi

\maketitle
\ifanonymous
  \pagestyle{plain}\thispagestyle{plain}
\fi
\ifarxiv
  \pagestyle{plain}\thispagestyle{plain}
\fi

\begin{abstract}
    Teaching concurrent programming is one of the most challenging aspects of computer science education
    due to the complexity of reasoning about thread interleavings and synchronization bugs.
    Traditional debugging approaches often fail to provide adequate insight into concurrent execution,
    leaving students struggling to understand and fix subtle concurrency issues.

    In this paper, we present our experience using Lincheck -- a testing framework for concurrent data structures --
    integrated with IntelliJ IDEA's debugger to teach concurrent programming.
    Our approach combines automated concurrency testing with interactive debugging features,
    including full execution trace, data structure state visualization,
    and time-travel debugging capabilities.

    We designed and delivered a four-day intensive course on concurrent programming,
    covering 22 coding tasks from basic locking schemes to advanced lock-free algorithms.
    We evaluated our approach in a corporate training setting with 52 professional software engineers,
    collecting quantitative and qualitative feedback on each Lincheck feature separately.
    Participants rated the recommendation of Lincheck for teaching at 4.90/5.0
    and the four debugging features between 4.46 and 4.75/5.0.
    In their open-ended answers, they describe starting from the failing scenario and turning to the visualization
    and time-travel debugging to understand a failure; the instructor's experience is that the low cost of writing
    Lincheck tests made an incremental, hands-on curriculum on advanced concurrent algorithms feasible in four days.
\end{abstract}

\section{Introduction}

Teaching concurrent programming poses one of the most significant challenges in computer science education. 
Students need to understand complex concepts, such as thread synchronization, race conditions, deadlocks, and nondeterministic execution behaviors, and they must also learn to reason about multiple execution paths simultaneously. Traditional debugging approaches, designed primarily for sequential programs, often prove inadequate for concurrent code. Bugs in concurrent programs may only appear under specific thread interleavings, making them difficult to consistently reproduce and analyze.

The challenge becomes especially pronounced when students implement complex concurrent data structures such as lock-free queues or hash tables. These data structures must maintain correctness properties like linearizability~\cite{herlihy1990linearizability} -- a fundamental correctness criterion that ensures operations appear to execute atomically at some point between their invocation and response. Students often struggle to identify subtle bugs that violate these properties, leading to frustration and reduced learning outcomes.

Recent advances in automated testing tools for concurrent programs offer promising solutions to these educational challenges. 
On the JVM, Lincheck~\cite{koval2023lincheck} --
a framework specifically designed for testing concurrent data structures --
can automatically generate different concurrent scenarios, examine them,
and detect linearizability violations, providing a detailed execution trace when finding an error.
With its IntelliJ IDEA integration, it becomes possible to navigate through this trace, observing
the current program state at any point in the trace,
and visualizing the current data structure state in a textbook style.
This functionality is designed to simplify debugging concurrent code and to reduce frustration and cognitive load.

We present our experience using Lincheck and its IntelliJ IDEA integration to teach concurrent programming. The combination addresses three needs:

\begin{enumerate}
\item \textbf{Automated bug detection}: Lincheck finds concurrency bugs that students would not find by testing manually, so students see and learn from failures they did not anticipate.

\item \textbf{Interactive debugging}: The IntelliJ IDEA plugin turns the execution trace into a debugging session in which students step forward and backward through the failed execution (time-travel debugging) and observe state changes.

\item \textbf{Visualization}: The plugin draws the data structure state at every step, so students do not have to reconstruct it from variable values.
\end{enumerate}

\para{Our Contribution}
We designed and delivered a four-day intensive course on concurrent programming
to 52 professional software engineers, 
covering 22 concurrent programming tasks 
that ranged from basic coarse-grained locking to advanced lock-free algorithms. 
Each task builds on the previous ones and introduces one new concept.
All these practical assignments used Lincheck for testing and debugging.
The course was delivered as corporate training to professional software engineers.

We evaluated the course with a post-course questionnaire.
Participants rated the recommendation of Lincheck for teaching at 4.90/5.0
and the four debugging features between 4.46 and 4.75/5.0:
short failing scenarios, execution traces, data structure visualization, and time-travel debugging.
Their open-ended answers describe how they used these features.

\begin{figure*}[t]
    \centering
    \includegraphics[width=\textwidth]{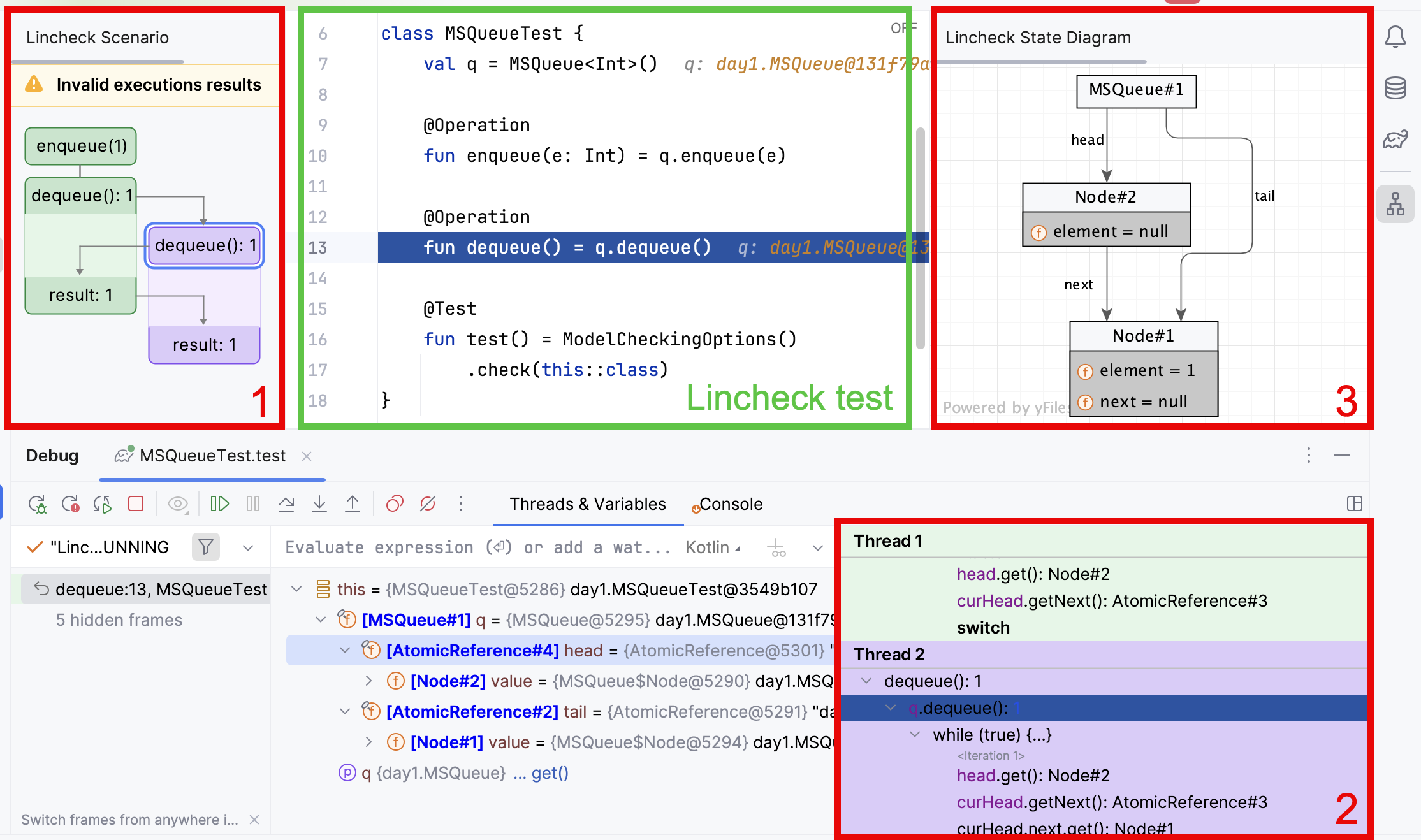}
    \caption{
        Lincheck integrated with IntelliJ IDEA showing
        (1) the failed scenario,
        (2) the navigable execution trace that leads to the error, and
        (3) the visualization of the current data structure state.
    }
    \Description{Screenshot of IntelliJ IDEA with the Lincheck plugin: the failed scenario panel on the left, the Lincheck test source code in the middle, the data structure visualization on the right, and the navigable execution trace in the debugger panel at the bottom.}
    \label{fig:lincheck-integration}
\end{figure*}

\section{Lincheck Overview}

This section briefly describes the Lincheck framework for testing concurrent data structures on the JVM, focusing on the major features we used teaching concurrent programming.

\begin{figure}[t]
    \centering
    \includegraphics[width=\columnwidth]{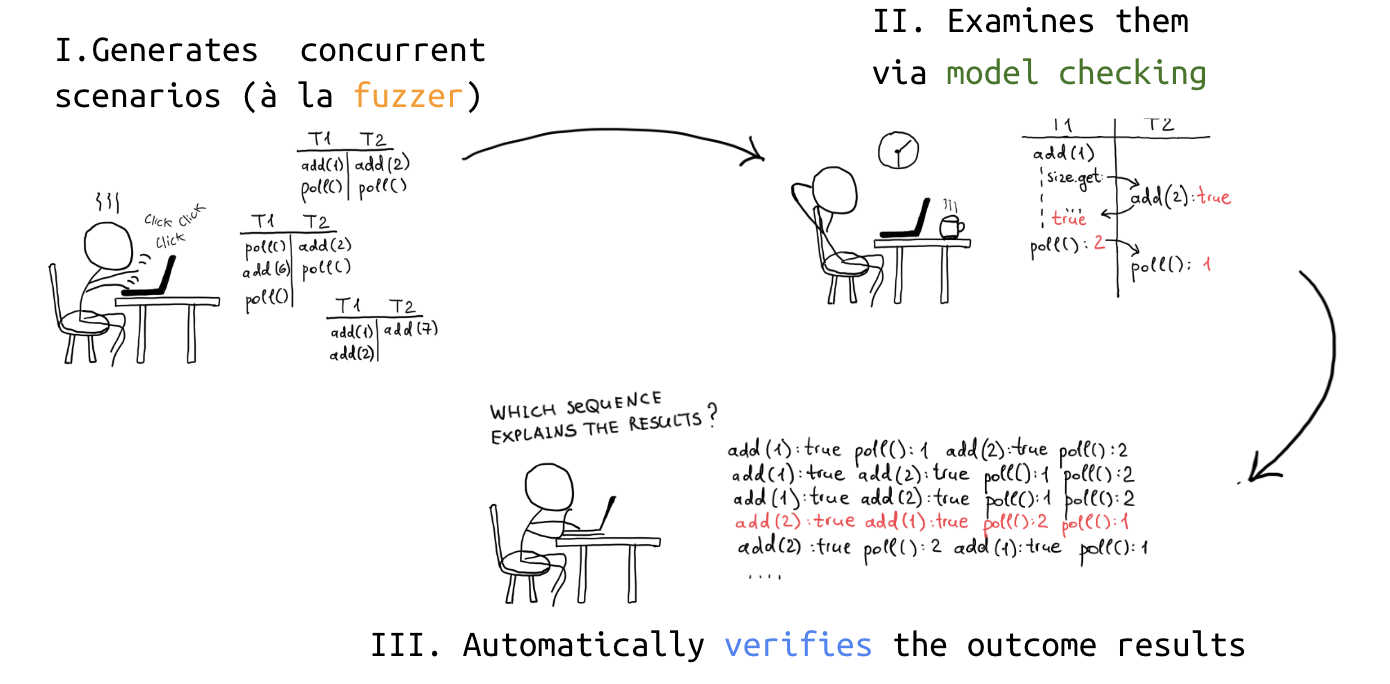}
    \caption{Lincheck testing workflow.}
    \Description{Three-stage workflow: Lincheck generates concurrent scenarios, examines them via model checking, and verifies the outcome results against the correctness property.}
    \label{fig:lincheck-workflow}
\end{figure}

\para{High-Level Design} Lincheck takes a list of data structure operations as input and automatically tests their concurrent execution.
The testing process can be broken down into three stages, as depicted in Figure~\ref{fig:lincheck-workflow}: 
(I) generating a set of concurrent scenarios by randomly distributing the provided operations across multiple threads, 
(II) examining each of the scenarios via model checking, and 
(III) verifying that each scenario invocation result satisfies the desirable correctness property (linearizability~\cite{herlihy1990linearizability} by default). 
If the outcome is incorrect, the invocation hangs, or the code throws an unexpected exception, the test fails with an error.

\para{Test Example}
Tests with Lincheck are declarative and concise --
see Figure~\ref{fig:lincheck-integration} for an example of testing a concurrent queue. 
First, the initial state of the data structure under test is specified in the constructor, which creates a new queue instance (line~7).
Then, all the queue operations are listed and marked with a special \texttt{@Operation} annotation (lines~9--13). 
Finally, the analysis is initiated by invoking \texttt{ModelCheckingOptions.check(..)} (lines~16--17).

When the test fails, Lincheck provides a minimized concurrent scenario
with a detailed execution trace that reproduces the error; 
see highlighted areas (1) and (2) in Figure~\ref{fig:lincheck-integration}.

\para{IntelliJ IDEA Plugin} 
Lincheck provides an integration with IntelliJ IDEA~\cite{potapov2024lincheck}, making it easier to observe and interact with the Lincheck output.
First, the \textit{failed scenario} is presented in a clear and readable format (highlighted area 1 in Figure~\ref{fig:lincheck-integration}),
making the correctness violation easy to grasp.
Then, the \textit{execution trace} (highlighted area 2) is fully navigable, 
so users can click on any trace point to stop the program right before the selected event, 
enabling time-travel debugging when exploring the trace. 
Finally, the \textit{data structure visualization} panel (highlighted area 3)
displays the current data structure state in a textbook style -- no need to draw it by hand.

\para{Worked Example}
Figure~\ref{fig:lincheck-integration} shows a typical debugging session from the first day of the course, on the Michael--Scott queue.
The failed scenario (area 1) is minimal: after a single \texttt{enqueue(1)}, two threads call \texttt{dequeue()} concurrently and both return~1,
which no sequential execution of a queue can produce.
The trace (area 2) shows why: both threads read the same \texttt{head} node and the same successor before either of them advanced \texttt{head};
the first thread is then preempted (the \texttt{switch} event), the second thread completes its \texttt{dequeue()},
and when the first thread resumes it returns the element it read earlier instead of detecting that \texttt{head} has moved and retrying.
The state diagram (area 3) shows the queue at the selected trace point -- the sentinel node still referenced by \texttt{head}, followed by the single node holding~1 --
which is exactly the picture a student would otherwise draw by hand to confirm the diagnosis.

\para{Educational Benefits}
The features above serve two educational purposes: they let instructors create new practical tasks cheaply, and they aim to reduce students' cognitive load when debugging incorrect solutions, so that more advanced data structures, such as concurrent hash tables, come within reach of a short course.
\section{Course Overview}
\label{sec:course-overview}

We developed and conducted a four-day intensive course on concurrent programming, 
focusing on a wide range of classic and modern concurrent data structures. 
All these data structure implementations are tested with Lincheck, 
using the IntelliJ IDEA plugin for interactive debugging. 

By the end of the course, participants are expected to be able to implement classic and modern concurrent algorithms, 
design correct synchronization for simple new problems, 
analyze their implementations for correctness, 
and debug concurrency issues with modern tooling.

\para{Design Principles} 
Our curriculum design incorporates three key pedagogical principles:

\begin{itemize}[nosep]
\item \textbf{Incremental tasks}: Each task introduces exactly one new concept or technique, splitting complex algorithms into multiple tasks; this keeps the cognitive load of every step manageable~\cite{sweller1988cognitive}.

\item \textbf{Practical assignments}: Participants implement every algorithm themselves, in line with the evidence that active learning outperforms passive instruction in STEM education~\cite{freeman2014active}.

\item \textbf{Tooling support}: Lincheck gives immediate feedback on each implementation attempt~\cite{hattie2007power}, so participants find and fix their errors without waiting for the instructor.
\end{itemize}

\para{Curriculum Structure} 
The course lasts for four days, covering 10 algorithms split into 22 practical tasks 
-- see Table~\ref{tab:curriculum} for details.
Each day has a distinct learning objective.
Day~1 introduces the two basic synchronization styles on familiar data structures:
coarse- and fine-grained locking on a toy bank, and lock-free programming with CAS on the Treiber stack and the Michael--Scott queue.
Day~2 focuses on lock-free linked structures and the techniques they require:
atomic snapshots via double collect, FAA-based queues over a segmented infinite array,
and removals from the middle of a queue via logical deletion.
Day~3 builds a multi-word CAS step by step, starting from lock-based versions
and arriving at the descriptor-based lock-free algorithm with DCSS.
Day~4 covers delegation-based synchronization with flat combining
and concludes with a concurrent open-addressing hash table, including resizing.
Each task ships as a Kotlin source file with a sequential or partial implementation to complete,
a short task description, and a Lincheck test that participants run from the IDE or the command line.

\begin{table*}[t]
\centering
\caption{Curriculum of the four-day course: 10 algorithms split into 22 tasks.}
\label{tab:curriculum}
\begin{tabular}{|m{\dimexpr0.40\textwidth-2\tabcolsep-\arrayrulewidth\relax}|m{\dimexpr0.60\textwidth-2\tabcolsep-2\arrayrulewidth\relax}|}
\hline
\textbf{Task} & \textbf{Description} \\
\hline
\rowcolor{gray!20} \multicolumn{2}{|c|}{\textbf{Day 1: Fundamental Synchronization}} \\
\hline
1--2. Toy bank implementation & \begin{itemize}[leftmargin=*,topsep=4pt,itemsep=0pt,parsep=0pt,partopsep=0pt] \item Coarse-grained (global) locking \item Fine-grained (per-account) locking \vspace{-5pt}\end{itemize} \\
\hline
3--4. Treiber stack with elimination~\cite{treiber1986systems,hendler2004scalable} & \begin{itemize}[leftmargin=*,topsep=4pt,itemsep=0pt,parsep=0pt,partopsep=0pt]
\item Classic lock-free Treiber stack
\item Elimination optimization technique
\vspace{-5pt}\end{itemize} \\
\hline
5. Michael--Scott queue~\cite{michael1996simple} & \begin{itemize}[leftmargin=*,topsep=4pt,itemsep=0pt,parsep=0pt,partopsep=0pt]
\item Classic lock-free queue algorithm
\vspace{-5pt}\end{itemize} \\
\hline
\rowcolor{gray!20} \multicolumn{2}{|c|}{\textbf{Day 2: Advanced Queues and Snapshots}} \\
\hline
6. Counters snapshot~\cite{afek1993atomic} & \begin{itemize}[leftmargin=*,topsep=4pt,itemsep=0pt,parsep=0pt,partopsep=0pt]
\item Double-collect technique for atomic snapshot
\vspace{-5pt}\end{itemize} \\
\hline
7--8. \texttt{FAA}-based queues~\cite{morrison2013lcrq} & \begin{itemize}[leftmargin=*,topsep=4pt,itemsep=0pt,parsep=0pt,partopsep=0pt]
\item Using \texttt{Fetch-and-Add} for synchronization with infinite array
\item Infinite array as a linked list of segments
\vspace{-5pt}\end{itemize} \\
\hline
9--12. Removals from the middle of a queue~\cite{harris2001pragmatic} & \begin{itemize}[leftmargin=*,topsep=4pt,itemsep=0pt,parsep=0pt,partopsep=0pt]
\item Logical removals in Michael--Scott queue
\item Linear-time non-parallel removals
\item Complete linear-time removals
\item Constant-time removals
\vspace{-5pt}\end{itemize} \\
\hline
\rowcolor{gray!20} \multicolumn{2}{|c|}{\textbf{Day 3: Multi-Word CAS and DCSS}} \\
\hline
13--15. \texttt{CAS2} with locking~\cite{harris2002practical} & \begin{itemize}[leftmargin=*,topsep=4pt,itemsep=0pt,parsep=0pt,partopsep=0pt]
\item Fine-grained locking approach
\item ``Locked'' state technique
\item Single-writer descriptor-based version
\vspace{-5pt}\end{itemize} \\
\hline
16--18. Lock-free \texttt{CAS2}~\cite{harris2002practical} & \begin{itemize}[leftmargin=*,topsep=4pt,itemsep=0pt,parsep=0pt,partopsep=0pt]
\item With provided DCSS for solving the ABA problem
\item Separate DCSS implementation
\item Complete \texttt{CAS2} implementation
\vspace{-5pt}\end{itemize} \\
\hline
\rowcolor{gray!20} \multicolumn{2}{|c|}{\textbf{Day 4: Flat Combining and Hash Tables}} \\
\hline
19. Flat-combining queue~\cite{hendler2010flat} & \begin{itemize}[leftmargin=*,topsep=4pt,itemsep=0pt,parsep=0pt,partopsep=0pt]
\item Delegation-based concurrency approach
\item Publication list with a single combiner thread
\vspace{-5pt}\end{itemize} \\
\hline
20--22. Open-addressing concurrent hash table & \begin{itemize}[leftmargin=*,topsep=4pt,itemsep=0pt,parsep=0pt,partopsep=0pt]
\item Single-writer implementation
\item Multiple writers implementation without resizing
\item Complete concurrent hash table
\vspace{-5pt}\end{itemize} \\
\hline
\end{tabular}
\end{table*}
\Needspace*{6\baselineskip}
\section{Evaluation}
\label{sec:evaluation}

To evaluate Lincheck and its IntelliJ IDEA plugin as teaching tools, we surveyed the 52 professional software engineers who took part in our four-day course. The evaluation focuses on (1) the Lincheck tool, (2) the pedagogical setup of the course, and (3) the participants' intent to adopt the learned material and the tool in their daily work. For the Lincheck tool, we address four features: (F1) short failing scenarios, (F2) detailed execution traces, (F3) data structure visualization, and (F4) time-travel debugging.

\subsection{Study Design}
\label{sec:study-design}

\para{Participants and setting}
The course was delivered twice (28 and 24 attendees) to a total of 52 professional software engineers from \anon[a large software company]{JetBrains}. Participants ranged from junior developers with limited concurrency experience to senior engineers working on systems code; the questionnaire itself collected no demographic data. One post-course question asked about prior familiarity with the material: 49/52 participants (94\%) reported that most of the material was new to them (22 chose ``most information was new to me'', 27 ``I already knew some things, but most parts were new to me''); the remaining three indicated that they knew almost everything but still learned something. On the general form, 51/52 participants rated ``I would recommend the course to other colleagues'' at 4 or 5 ($M = 4.81$), and 47/52 answered ``Yes'' to ``Did the course meet your expectations?''.

\para{Format and instructor role}
Each course iteration ran over four consecutive days in a classroom setting. A typical day consisted of short conceptual introductions followed by long hands-on slots in which participants implemented and tested the tasks described in Table~\ref{tab:curriculum} on their own machines, using IntelliJ IDEA with the Lincheck plugin. A single instructor was present in the room and answered questions on demand.

\para{Instrument}
We chose a post-course questionnaire as the instrument to assess the course. It has the benefit of simplicity, although it does not allow us to compare between groups or to compare effects before and after the course. Every participant filled in the questionnaire anonymously (no personal identifiers, no email) at the end of the course. It consisted of the general post-course feedback form and a Lincheck-specific part. The general form asked about prior familiarity with the material, whether the course met expectations, whether participants would recommend it to colleagues, and whether they expect to use the material at work, and it had four open-ended questions about the course: \emph{How would you improve the course structure?} (D1), \emph{What did you like most in the course?} (D2), \emph{What did you dislike most in the course?} (D3), and \emph{How would you improve the course?} (D4). The Lincheck-specific part combined nine 5-point Likert items (1 = Strongly Disagree, 5 = Strongly Agree) with six open-ended questions, limited to 300 characters per answer, and was designed to take about 15 minutes. Table~\ref{tab:detailed-ratings} lists the Likert items in shortened form.

\para{Hypotheses}
The Lincheck-specific part was designed to test 7 hypotheses about the educational effectiveness of Lincheck as perceived by the participants (all items are self-reports). Grouped by the three foci named above, with the Likert items that test them given in column \textbf{H} of Table~\ref{tab:detailed-ratings}:

\noindent\emph{(1) Tool:}
\begin{itemize}[nosep,leftmargin=*]
\item \textbf{H1} (F1): Short failing scenarios reduce perceived debugging difficulty.
\item \textbf{H2} (F2): Detailed execution traces facilitate bug localization.
\item \textbf{H3} (F3): Step-by-step visualization enhances understanding of concurrent behavior.
\item \textbf{H4} (F4): Time-travel debugging decreases debugging time.
\item \textbf{H6}: Lincheck boosts confidence and recommendation intent for educational use.
\end{itemize}
\noindent\emph{(2) Course:}
\begin{itemize}[nosep,leftmargin=*]
\item \textbf{H5}: Incremental Lincheck-guided tasks improve conceptual understanding of concurrency.
\end{itemize}
\noindent\emph{(3) Adoption:}
\begin{itemize}[nosep,leftmargin=*]
\item \textbf{H7}: Participants intend to adopt Lincheck (or similar) in daily development work.
\end{itemize}

\para{Open-ended questions}
The six Lincheck-specific questions ask for concrete examples. Q1--Q5 concern the tool and Q6 concerns adoption; the hypotheses in parentheses are those assigned when the questionnaire was designed:
\begin{itemize}[nosep,leftmargin=*]
\item \textbf{Q1, Short failing scenarios (F1; H1, H5).} \emph{How did the concise counter-example generated by Lincheck influence your strategy for locating and fixing the bug? Provide a brief example.}
\item \textbf{Q2, Execution trace (F2; H2).} \emph{Describe one or two situations where the trace either accelerated or slowed your debugging. What did you learn from it?}
\item \textbf{Q3, Visualization (F3; H3, H5).} \emph{Recall one or two moments when the data-structure visualization clarified a concurrency issue for you. What specific insight did it give?}
\item \textbf{Q4, Time-travel (F4; H4).} \emph{In what way did stepping backward in the trace change your debugging workflow or efficiency?}
\item \textbf{Q5, One-change wishlist (tool; H7).} \emph{If you could add or modify just one feature in Lincheck to make it more valuable for teaching or daily development, what would it be and why?}
\item \textbf{Q6, Real-world adoption (adoption; H7).} \emph{Where, specifically, do you anticipate using Lincheck in your day-to-day work? List any factors that might hinder or delay that adoption.}
\end{itemize}

The course itself, focus (2), is covered by the two Likert items of H5 and by D1--D4.

\para{Analysis of the Likert items}
For each item we report the median, the interquartile range, the mean, the share of answers at 4 or 5, and the full response distribution (Table~\ref{tab:detailed-ratings}, Figure~\ref{fig:distribution-chart}), as well as the means of the two cohorts.

\para{Analysis of the open-ended answers}
We coded every substantive answer to Q1--Q6 (longer than five characters; 282 of the 312 cells) with the twelve codes listed in Table~\ref{tab:qualitative-themes}: eight perceived benefits, adoption intent and adoption barrier, tool friction, and feature request. Two further codes mark positive answers that name no specific benefit and answers with nothing codable. An answer can receive several codes. The answers to D1--D4 were coded in the same way with a separate set of codes. We followed a codebook approach: the codebook was derived from a first reading of all answers and then applied to every answer by a large language model (Anthropic Claude, \texttt{claude-fable-5-1}, September 2026) operated by one of the authors; the authors checked the labels manually, but there was no independent second coding.

\subsection{Quantitative Results}
\label{sec:quantitative}

\para{Overview}
\emph{Would recommend for teaching} has the highest score ($M = 4.90$; 92\% chose the maximum). Among the four features, \emph{time-travel debugging} (F4, $M = 4.75$) is rated above \emph{data visualization} (F3, $M = 4.62$) and the text-based \emph{execution trace} (F2, $M = 4.46$), but the differences are small (at most 0.3 of a scale point), so we do not read them as a ranking. The ordering agrees with the open-ended answers, where time-travel and visualization are singled out most often and the trace is criticized most often. The only mean below 4.0 is \emph{Plan to use in daily work} ($M = 3.52$); in the answers to Q6, participants attribute this to the absence of concurrent code in their projects.

\para{Hypotheses}
Eight of the nine items have median 5.0 and at least 90\% of their answers at 4 or 5. All items are self-reports: participants perceived the benefits stated in H1--H6; we did not measure them. H7 is supported only in part: \emph{Plan to use in daily work} has median 4.0 and 52\% of its answers at 4 or 5.

\begin{table}[t]
\centering
\footnotesize
\setlength{\tabcolsep}{2pt}
\caption{Per-item Likert ratings ($n = 52$; 1 = Strongly Disagree, 5 = Strongly Agree). \textbf{H}: hypothesis the item tests (Section~\ref{sec:study-design}); \textbf{M}: mean; \textbf{Mdn}: median; \textbf{IQR}: first and third quartile; \textbf{\%4--5}: share of participants who answered 4 or 5.}
\label{tab:detailed-ratings}
\begin{tabular}{|l|c|c|c|c|c|}
\hline
\textbf{Item} & \textbf{H} & \textbf{M} & \textbf{Mdn} & \textbf{IQR} & \textbf{\%4--5} \\
\hline
\multicolumn{6}{|l|}{\textit{Learning \& Curriculum}} \\
\hline
Incremental structure aided understanding & H5 & 4.69 & 5.0 & 4--5 & 98\% \\
Task splitting helped implementation     & H5 & 4.73 & 5.0 & 5--5 & 94\% \\
\hline
\multicolumn{6}{|l|}{\textit{Tool Features \& Debugging}} \\
\hline
F1: Short failing scenarios easy to grasp & H1 & 4.56 & 5.0 & 4--5 & 92\% \\
F2: Execution trace guided debugging      & H2 & 4.46 & 5.0 & 4--5 & 90\% \\
F3: Data visualization reduced debug time & H3 & 4.62 & 5.0 & 5--5 & 90\% \\
F4: Time-travel reduced debug time        & H4 & 4.75 & 5.0 & 5--5 & 94\% \\
\hline
\multicolumn{6}{|l|}{\textit{Confidence \& Adoption}} \\
\hline
Increased confidence in correctness      & H6 & 4.52 & 5.0 & 4--5 & 92\% \\
Would recommend for teaching             & H6 & 4.90 & 5.0 & 5--5 & 98\% \\
Plan to use in daily work                & H7 & 3.52 & 4.0 & 3--4 & 52\% \\
\hline
\end{tabular}
\end{table}

\begin{figure*}[t]
\centering
\includegraphics[width=0.95\textwidth]{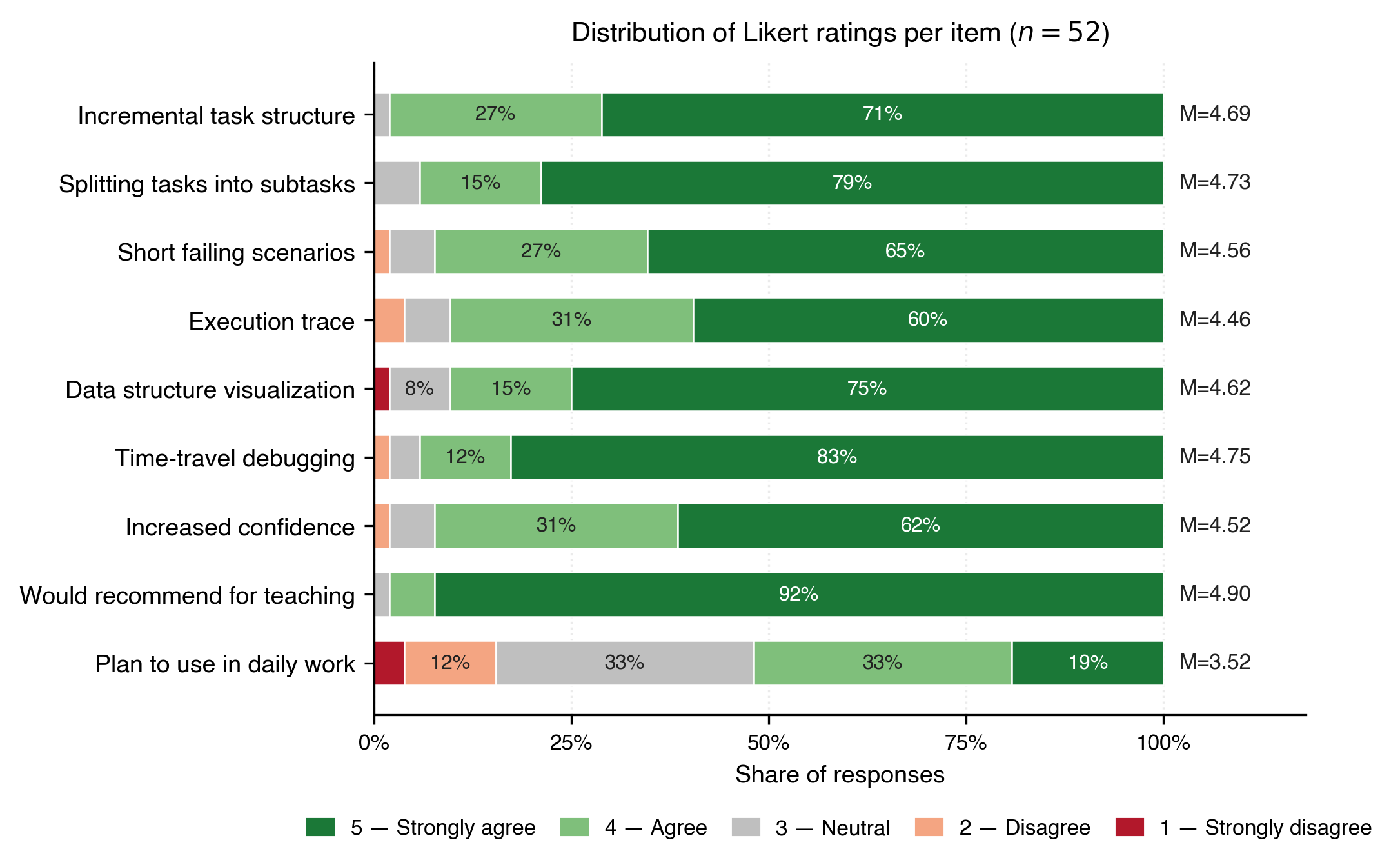}
\caption{Per-item distribution of the 5-point Likert ratings ($n = 52$): share of participants who chose each rating, from \emph{Strongly disagree} (1, dark red) to \emph{Strongly agree} (5, dark green). Labels are shown for segments wider than 7\%; the mean $M$ is given on the right.}
\Description{Horizontal stacked bar chart with one bar per questionnaire item, showing the percentage of responses for each rating from 1 to 5. All bars are dominated by ratings 4 and 5 except the item on daily use, whose responses spread from 1 to 5.}
\label{fig:distribution-chart}
\end{figure*}

\para{Response distribution}
Figure~\ref{fig:distribution-chart} shows the full distributions. For the eight educational items, 5 alone accounts for 60--92\% of the answers and almost all remaining answers are 4, a strong ceiling effect; \emph{Plan to use in daily work} is the only item with a flat distribution and noticeable mass below the midpoint.

\para{Cohort comparison}
Each of the eight educational items has a mean above 4.1 in both cohorts (first, $n = 28$; second, $n = 24$). The largest difference is for \emph{Execution trace guided debugging}, 4.71 in the first cohort versus 4.17 in the second; all other items differ by at most 0.35. The trace is also the feature that draws the most critical open-ended comments.

\subsection{Qualitative Insights}
\label{sec:qualitative}

We first report the answers to Q1--Q4, one question per feature (F1--F4) and hypothesis (H1--H4), each with one verbatim quotation, and then the codes across all six questions (Table~\ref{tab:qualitative-themes}); Q5 and Q6 are covered in Section~\ref{sec:adoption}.

\para{Q1: Short failing scenarios (F1, H1)}
Thirty-four of the 47 substantive answers to Q1 say the minimized scenario made the bug easy to understand or locate, and nine describe the same workflow: reason about the scenario by hand first, and open the trace, the visualization, or time-travel only when that is not enough.

\begin{quote}\itshape
``The shortness of scenarios really pinpoints the places in code that are the issue, so you don't roam around the code too much. Rather, you instantly know where to focus on, since there are few possibilities.''
\end{quote}

\para{Q2: Execution trace (F2, H2)}
The textual trace is the most divided feature. Seventeen of the 48 substantive answers to Q2 credit it with making the failure understandable and twelve with saving time, but 19 report friction: traces too long or too wide for the IDE window, overwhelming for a fundamentally wrong solution, or unclear about where a thread switch happened. Several participants skipped the textual trace and navigated it through time-travel debugging instead. The two features are two views of the same artifact: in the plugin, the time-travel cursor moves along the trace, so any improvement to the trace benefits time-travel as well.

\begin{quote}\itshape
``In many situations it allowed me to quickly understand the situation in detail, e.g.\ see situations where a race condition happens and another thread modifies state unexpectedly.''
\end{quote}

\para{Q3: Visualization (F3, H3)}
Of the 50 substantive answers to Q3, 39 attribute their insight to seeing the structure, in particular for linked structures (Michael--Scott queue with removals), for arrays of references and descriptors (CAS2, DCSS), and for spotting that the wrong kind of object was stored. Several add that it replaced drawing the structure by hand.

\begin{quote}\itshape
``It was very useful when debugging data structures. For example, MSQueue with constant removal. It allowed me to quickly see the structure as a whole to understand the inconsistency and find the moment it appeared. Without it, I would have to draw many schemes manually.''
\end{quote}

\para{Q4: Time-travel (F4, H4)}
Of the 49 substantive answers to Q4, 26 describe stepping back and forth through the execution, and 15 say explicitly that it removes the need to rerun the test with new breakpoints to inspect a bad state.

\begin{quote}\itshape
``There was suddenly no need to keep rerunning a test and set up breakpoints in a complicated way to reach a state one suspects to be the source of problems, or painstakingly step through parts of the execution. Instead, one could use time-travel to find the problematic situation and quickly verify it.''
\end{quote}

\para{Codes across Q1--Q6}
Table~\ref{tab:qualitative-themes} gives the frequency of every code over the 282 substantive answers, as a share of responses (\emph{\%~resp.}) and as the share of the 52 participants who received the code at least once (\emph{\%~ppl.}). Forty-nine participants describe at least one concrete benefit. \emph{Easy to understand / localize} is the most common code (42 participants) and is spread over the scenario, trace, visualization, and time-travel questions, consistent with the high Likert scores. \emph{Visual clarity} (39) comes almost only from the visualization question; \emph{step-by-step navigation} (31) and \emph{no re-runs or breakpoints} (15) almost only from the time-travel question, which participants describe mainly as stepping through the execution without restarting the test. \emph{Reduced debugging time} is named explicitly by 25 participants, mostly for the trace and time-travel. \emph{Changed workflow} (17) mostly describes the scenario-first workflow mentioned under Q1; \emph{reproducibility} (5) and \emph{confidence} (3) are rarely mentioned spontaneously.

The responses are not uniformly positive. Thirty-three participants report at least one point of \emph{tool friction}, concentrated in the trace question (19 of 48 answers) and the wishlist question (19 of 42). Thirty-three name an \emph{adoption barrier} and 28 express \emph{adoption intent}; 17 do both, naming a place where they would use Lincheck and a reason why they currently cannot. Both adoption codes come almost only from Q6, which asks about day-to-day use directly.

\begin{table}[t]
\centering
\footnotesize
\setlength{\tabcolsep}{4pt}
\caption{Codes assigned to the 282 substantive answers to Q1--Q6 (six questions $\times$ 52 participants minus 30 blank or placeholder cells). A response can carry several codes; 12 responses are positive without naming a specific benefit, and 29 contain nothing codable. \textbf{Mentions}: responses carrying the code; \textbf{\%~resp.}: share of the 282 responses; \textbf{Ppl.}: participants (of 52) with the code in at least one answer; \textbf{\%~ppl.}: their share.}
\label{tab:qualitative-themes}
\begin{tabular}{|l|c|c|c|c|}
\hline
\textbf{Code} & \textbf{Mentions} & \textbf{\% resp.} & \textbf{Ppl.} & \textbf{\% ppl.} \\
\hline
\multicolumn{5}{|l|}{\textit{Perceived benefits}} \\
\hline
Easy to understand / localize   & 89 & 31.6\% & 42 & 80.8\% \\
Visual clarity                  & 42 & 14.9\% & 39 & 75.0\% \\
Step-by-step navigation         & 37 & 13.1\% & 31 & 59.6\% \\
Reduced debugging time          & 31 & 11.0\% & 25 & 48.1\% \\
Changed workflow                & 19 &  6.7\% & 17 & 32.7\% \\
No re-runs or breakpoints       & 15 &  5.3\% & 15 & 28.8\% \\
Reproducibility / determinism   &  6 &  2.1\% &  5 &  9.6\% \\
Confidence                      &  3 &  1.1\% &  3 &  5.8\% \\
\hline
\multicolumn{5}{|l|}{\textit{Adoption}} \\
\hline
Adoption intent                 & 28 &  9.9\% & 28 & 53.8\% \\
Adoption barrier                & 33 & 11.7\% & 33 & 63.5\% \\
\hline
\multicolumn{5}{|l|}{\textit{Criticism and requests}} \\
\hline
Tool friction                   & 47 & 16.7\% & 33 & 63.5\% \\
Feature request                 & 42 & 14.9\% & 33 & 63.5\% \\
\hline
\end{tabular}
\end{table}

\subsection{Adoption and Wishlist}
\label{sec:adoption}

The answers on real-world adoption (Q6) and on a one-change wishlist (Q5) help to understand why \emph{Plan to use in daily work} (3.52) is rated lower than the other items.

\para{Q6: Adoption barriers (H7)} Few participants name the tool itself as the obstacle. The recurring reason for not using Lincheck day-to-day is that many participants do not write their own concurrent data structures in their main project; they use library primitives or work on a non-JVM platform. Participants who do work on concurrent code (queues in a CI server, custom collection libraries, build pipelines) plan to add Lincheck tests. This agrees with the item ``Do you find the course material useful at work?'': 31/52 (60\%) selected ``I will not use the knowledge directly, but will use the built intuition'' and 21/52 (40\%) ``The learned material will be useful periodically''. The moderate rating therefore appears to reflect what participants work on rather than what they think of the tool.

\para{Q5: Wishlist (H7)} The most frequent wishes correspond to the friction points reported below and concern the IDE plugin rather than the testing engine. Several participants also asked for the visualization and time-travel modes in the regular IntelliJ debugger.

\subsection{Friction and Criticism}
\label{sec:criticism}

\para{Tool friction} The 47 friction responses fall into three groups. The largest concerns the textual trace: long, wide, hard to read in the IDE window, overwhelming for a fundamentally wrong solution, and not always clear about where a thread switch happened; several participants skipped it and went straight to time-travel and the visualization. The second group concerns plugin defects observed during the course: a visualization that showed a stale state or did not follow the time-travel cursor, object names that changed between steps, trace items that were not clickable, and clicks in one thread that jumped to another. The third concerns turnaround and discoverability: waiting 30--60 seconds for a test to re-run after each fix, and no visible onboarding for the plugin, so that at least one participant discovered the panels only when the instructor showed them. All of these concern the plugin's user interface.

\para{Course-level criticism (D1--D4)} Of the five participants who did not answer ``Yes'' to the expectations question, two had expected more theory and formal reasoning, one wanted reference solutions the next day, one more directly applicable content, and one found the course above expectations. D1, D3, and D4 asked what participants disliked and how they would improve the course; 44 participants wrote at least one substantive answer (96 answers), coded with the same procedure. The most frequent point (18 participants) is pace and difficulty: long hours, tasks hard to finish in the allotted time, and the demotivating effect of getting stuck on a step the next task builds on. Fifteen asked for more theory and explanation before the tasks; twelve asked for the slides or a recording to be available while working (slides were shared only at the end of each day); nine asked for reference solutions or a discussion of solutions afterwards; ten wanted a longer course or more topics. Lincheck appears in this criticism only through slow test runs and a wish to introduce it even earlier (six participants). Asked what they liked most (D2, 48 answers), participants most often named the hands-on tasks (19), the topics and the intuition gained (17), and the incremental structure (13). Most of the criticism concerns the pace of the course and the support available to participants who fall behind.

\subsection{Instructor Perspective}
\label{sec:instructor}

The participant feedback is complemented by the experience of the instructor, one of the authors, who designed the curriculum and the Lincheck tests. These observations are anecdotal and concern course preparation, delivery, and the instructor's workload.

\para{Course preparation} Writing a Lincheck test for a typical task took the instructor about 5 minutes (specifying the constructor and the operations to test), against roughly 20 minutes for a hand-written stress test covering a comparable subset of behaviors. The declarative tests also enabled two patterns that would be hard to support otherwise: (i) adding new tasks at low marginal cost, and (ii) treating non-trivial helper functions as ``atomic'' operations in early tasks and deferring their implementation to later tasks while still checking overall correctness.

\para{In-class delivery} In class, the plugin made it possible to reproduce a concurrency bug deterministically on the projector and to discuss algorithm-level questions (``what invariant is broken here?'') instead of struggling to provoke the bug live.

\para{Reduced reliance on the instructor} For most of the course the instructor was rarely needed to explain \emph{what} had gone wrong: participants localized bugs themselves with the failed scenario, the visualization, and time-travel, and consulted the instructor about algorithmic decisions. An unplanned incident points the same way: in one afternoon session a plugin bug disabled the visualization and time-travel panels while the test runner kept working and emitted only the textual trace, and help requests increased noticeably until the plugin was restored.

In the instructor's judgment, these factors are what made it possible to reach descriptor-based multi-word CAS and concurrent open-addressing hash tables within four days.

\subsection{Threats to Validity}
\label{sec:limitations}

\para{Single instructor, single organization} Both iterations were taught by the same instructor, and all participants worked for \anon[a single large software company]{JetBrains}. This may inflate positive responses (instructor enthusiasm, social desirability) and limits external validity. Participants were not necessarily aware that the instructor is a Lincheck author, which reduces but does not remove the first risk; the responses were anonymous. The second concern requires replication in other organizations and in undergraduate courses, which we plan. We have taught comparable material at universities with similar informal feedback, but collected no questionnaire data there and make no quantitative claim about that audience.

\para{Courtesy and survivorship bias} The participants had just completed a four-day course they found instructive and enjoyable, and they answered the questionnaire at its end. Grateful and polite participants tend to give at least a 4, and participants who did not find the course worthwhile are unlikely to have stayed until the final questionnaire. The ceiling effect in Table~\ref{tab:detailed-ratings} is consistent with this bias. We therefore read the absolute ratings as an upper bound and rely on relative evidence: the daily-use item shows that participants did use the lower half of the scale when it applied, 33 participants reported friction with the tool, and 44 criticized aspects of the course (Section~\ref{sec:criticism}).

\para{Self-report bias} Debugging time and difficulty were perceived, not measured: we collected no IDE telemetry. The open-ended answers (Table~\ref{tab:qualitative-themes}) are self-reports as well.

\para{Qualitative coding} The open-ended answers were coded by a language model against our codebook. The authors checked the labels manually, but there was no independent second coding and hence no inter-rater reliability figure. We publish the codebook, every label with its rationale, and the answers, so the coding can be audited and redone. The model coding replaced an initial keyword-matching pass; the two agree only moderately (Cohen's $\kappa$ between 0.15 and 0.58 over the eight codes both cover), mainly because keyword matching counted negated statements (``I will probably never use it \ldots\ in my daily work'' as adoption intent) and missed paraphrases. Theme frequencies should therefore be read as approximate.
\section{Discussion}
\label{sec:discussion}

This section summarizes what we take from Section~\ref{sec:evaluation} for teaching and what we plan to change in the tool.

\subsection{Five Takeaways}

\para{Navigable state view over textual trace} The two features participants single out most often, data structure visualization (F3) and time-travel debugging (F4), both show the program \emph{state} at every step and let students move through it deterministically. The textual trace (F2) draws the most criticism (19 of 48 answers, Section~\ref{sec:criticism}) and is the only feature whose rating differs noticeably between the two cohorts. The Likert means agree, although the differences between the feature items are small (Section~\ref{sec:quantitative}). In this course, the navigable state view, more than the textual trace, was what participants used to understand failures.

\para{Debugging starts from the counter-example} Many participants describe a workflow that starts from the minimized failing scenario (F1) and turns to the trace and time-travel only when the scenario alone is not enough (Section~\ref{sec:qualitative}).

\para{Educational value and daily adoption differ} The one moderate rating, \emph{plan to use in daily work}, was explained by participants with their current projects, which rarely involve hand-written concurrent data structures (Section~\ref{sec:adoption}). In this setting, adoption intent says little about the educational value of the tool.

\para{Cheap tests make small tasks affordable} The high ratings of the two curriculum items (H5) and the instructor's observations (Section~\ref{sec:instructor}) suggest that an intensive course can be organized around many small, tool-checked tasks: a Lincheck test for a new task is quick to write, and students get immediate feedback from the failing scenario, the visualization, and time-travel instead of waiting for the instructor.

\para{Support for participants who fall behind} The criticism in Section~\ref{sec:criticism} follows from the design principles in Section~\ref{sec:course-overview}: incremental, practice-heavy tasks suit most participants, but a participant who gets stuck on a step the next task builds on loses the rest of the day. The remedies participants asked for are modest: reference solutions or a short solution discussion the next morning, slides available during the tasks, and a second instructor or structured peer help. A minority also asked for more theory before the tasks, from invariants and linearization points to formal proofs; a tool that shows what went wrong does not replace an explanation of why the correct algorithm works.

\subsection{Future Work}

Almost all wishlist responses (Section~\ref{sec:adoption}) concern the IDE plugin rather than the testing engine and point in one direction: making the visualization and time-travel panels usable beyond Lincheck-driven runs. Decoupling them from the test runner is the next step on the tool side.
\section{Related Work}

We relate our work to concurrent programming education, automated testing of concurrent programs, and educational tools.

\subsection{Concurrent Programming Education}

Teaching concurrent programming has been recognized as a significant challenge in computer science education for decades~\cite{andrews2000concurrent,lamport2009teaching}. Lamport~\cite{lamport2009teaching} argued that students should reason about concurrent algorithms in terms of state and invariants rather than program text alone, motivating the visualization of the program state that our work provides through Lincheck's IntelliJ IDEA plugin.

L\"onnberg and Berglund~\cite{lonnberg2008students} used phenomenography to study students' understandings after concurrent-programming assignments and found that conceptions vary most in debugging and testing. Lewandowski et al.~\cite{lewandowski2007commonsense} asked beginning CS1 students, before any training on concurrency, what can go wrong when several people sell seats to the same concert: almost all recognized the race condition and most proposed a solution, but beginners proposed coarse, centralized solutions rather than the finer-grained schemes of more experienced students. Intuition about \emph{what can go wrong} thus tends to precede understanding of \emph{how to control it at a fine granularity}, which is where an integrated tool like Lincheck can help. Our evaluation extends this line of work to practicing engineers solving tasks they would meet in real systems code rather than novices in an introductory course.

A complementary line of work asks \emph{what} should be taught. Marowka~\cite{marowka2008think} argued that multicore makes parallelism a mainstream concern that introductory courses should teach alongside sequential thinking, and Prasad et al.~\cite{prasad2018keeping} collected efforts to keep parallel, distributed, and high-performance computing in CS curricula aligned with hardware and language trends. We complement these proposals with a concrete, tool-supported curriculum (Section~\ref{sec:course-overview}) for contemporary lock-free data structures.

\subsection{Automated Testing for Concurrent Programs}

Automated testing of concurrent programs rests on linearizability as introduced by Herlihy and Wing~\cite{herlihy1990linearizability}. \emph{Stress testers} such as JCStress~\cite{jcstress} run user-written concurrent scenarios repeatedly under varied scheduling pressure; they are simple to deploy but offer little help in localizing a bug once it is triggered. \emph{Systematic explorers} enumerate thread interleavings under a bounded search: CHESS~\cite{musuvathi2008finding} pioneered bounded-preemption enumeration for C\# programs, and Line-Up~\cite{burckhardt2010lineup} added automatic linearizability checking on top of it. Java Pathfinder~\cite{visser2003model} explores program state spaces at the bytecode level, Concuerror~\cite{gotovos2011test} targets Erlang, GenMC~\cite{kokologiannakis2021genmc} scales stateless model checking to weak memory models, and Fray~\cite{li2025fray} brought controlled concurrency testing to real-world JVM applications. Coyote/Nekara~\cite{agarwal2021nekara} exposes these ideas as a programmable scheduler API that can be embedded into existing applications.

Lincheck~\cite{koval2023lincheck} is a systematic explorer for the JVM, like Fray. Inspired by JCStress and by CHESS/Line-Up, it differs in its declarative test API: users specify \emph{what} operations to examine, and the framework generates scenarios, runs them under bounded model checking, and reports a minimized failing trace with a textual explanation. Its IntelliJ IDEA plugin~\cite{potapov2024lincheck} replays that trace deterministically in the IDE with data structure visualization and time-travel debugging.

These tools find concurrency bugs well, but almost all target experts, typically researchers and library authors, and report failures as raw schedules or stack traces without IDE integration, state visualization, or time-travel. We use those features to make Lincheck usable as a teaching device, and we evaluate each of them separately (Section~\ref{sec:evaluation}).

\subsection{Educational Technology}

Visualization systems such as JHAV\'E~\cite{naps2000jhave} and the survey by Shaffer et al.~\cite{shaffer2010algorithm} have demonstrated the effectiveness of visual approaches for teaching algorithms and data structures, although most of this work targets sequential algorithms. Educational IDEs such as BlueJ~\cite{kolling2003bluej} and DrJava~\cite{allen2002drjava} show how tight tool integration can reduce cognitive overhead and improve learning outcomes. Closer to our work, JavaWiz~\cite{weninger2025javawiz} combines a trace-based graphical debugger with memory, flowchart, and data structure views and supports time-travel stepping, but targets introductory sequential Java programming. Our work extends these principles to concurrent data structures, where the artifact under inspection is no longer a single deterministic execution but a space of possible interleavings.

\subsection{Debugging Tools for Education}

Debugging tools for education have focused on sequential programs. Whyline~\cite{ko2004whyline} lets users ask ``why'' and ``why not'' questions about a single execution, and record-and-replay debuggers~\cite{ronsse1999recplay} showed the value of deterministic replay for understanding program behavior. Our integration targets concurrent programs: Lincheck synthesizes the failing schedule, the IDE replays it deterministically, and the visualization shows the data structure state at every step, with backward and forward navigation along the same trace.
\section{Conclusion}
\label{sec:conclusion}

We have presented a four-day intensive course on concurrent data structures in which all 22 tasks are tested with Lincheck and debugged through its IntelliJ IDEA plugin, evaluated with 52 professional software engineers. The four Lincheck features received mean ratings between 4.46 and 4.75 on a five-point scale, and 92\% of the participants gave the maximum score to recommending Lincheck for teaching concurrency. The open-ended answers describe how the features were used: participants start from the failing scenario, turn to the trace and the visualization when the scenario alone is not enough, and use time-travel to inspect a suspicious state without re-running the test. The one moderate rating, the intent to use Lincheck at work, was explained by participants with their day-to-day codebases. The criticism concerned the pace of the course, the missing reference solutions, and the textual trace. On the instructor side, the low cost of a Lincheck test made it feasible to build the course from many small tasks and to reach descriptor-based multi-word CAS and concurrent hash tables within four days. The ratings come from a single organization, a single instructor, and an audience inclined to rate a course it had just completed favorably, so we plan to replicate the study in other organizations and in undergraduate courses.

\bibliographystyle{IEEEtran}
\bibliography{bibliography}

\end{document}